\documentclass[conference]{IEEEtran}
\usepackage{cite}
\usepackage{xurl}
\usepackage{amsmath,amssymb,amsfonts}
\usepackage{algorithmic}
\usepackage{graphicx}
\usepackage{textcomp}
\usepackage{xcolor}
\usepackage{enumitem}
\usepackage{xspace}
\usepackage{subcaption}
\usepackage{pifont}
\usepackage{booktabs}

\newcommand{\sysname}{\textsf{Rhapsody}\xspace}
\newcommand{\sysh}{\textsf{Rhapsody-HW}\xspace}
\newcommand{\syse}{\textsf{Rhapsody-EM}\xspace}
\renewcommand{\paragraph}[1]{\noindent\textbf{#1}}

\begin{document}
\title{Rhapsody: Efficient LLM Decoding at Scale \\ via GPU-CSD Orchestration}
\author{Chenxuan Yao, Hua Cheng, Mingqi Li, Feifan Liu, Lin Wang, Yuchong Hu, Chuang Gan, Dan Feng,\\Shai Aviram Bergman, and Ji Zhang}
\maketitle

\begin{abstract}
LLM decoding at million-token scale faces complementary hardware limitations:
GPUs provide sufficient compute but lack KV cache capacity, while computational storage devices (CSDs) can hold much larger KV caches but suffer from limited compute for attention. We observe that long-context LLMs often adopt \textit{sparse attention}, whose two operators exhibit complementary resource demands: Lightning Indexer (IDX) is compute-intensive with a compact cache, and Sparse Flash Attention (SFA) is storage-intensive with bounded computation. This match between operator demands and device capabilities motivate us to propose \sysname, a GPU-CSD orchestration system that executes IDX on GPUs and SFA on CSDs for efficient LLM decoding at scale. \sysname further integrates KV caching, KV placement, and pipelining to improve throughput. At million-token context and near-trillion-parameter model scales, \sysname achieves 5.8$\times$ and 23$\times$ the decoding throughput of the GPU-only and CSD-only baselines, respectively.
\end{abstract}
\section{Introduction}
\label{sec:intro}

Since the proposal of the \textit{attention} mechanism~\cite{vaswani2017attention}, large language models (LLMs) have advanced rapidly. LLM inference consists of two phases: \textit{prefilling}, which processes the input tokens to establish the initial \textit{context}, and \textit{decoding}, which generates new tokens one at a time and adds them to that context. During decoding, attention accesses historical keys and values from \textit{KV caches} to avoid recomputing them. 

Driven by the growing demands of LLM applications such as code generation~\cite{zhang-etal-2024-codeagent,openai2025codex} and AI agents~\cite{anthropic2025longrunning,manus2025contextengineering}, the context lengths have scaled from thousands of tokens (e.g., 2K for OPT-13B~\cite{zhang2022opt}) to a million tokens (e.g., 1M for GLM-5.3~\cite{glm5report}). Longer contexts grow both KV-cache footprint and attention computation. For example, decoding GLM-5.3 model at one million context scale requires the KV cache size of 1.6 TB and the attention computation of 140 GFLOPs (see details in \S\ref{sec:motivation}).

Conventional LLM decoding on GPUs~\cite{vllm,dao2024flashattention2} executes attention on streaming multiprocessors (SMs) and stores KV caches in high-bandwidth memory (HBM), but its limited capacity constrains KV-cache size for efficient decoding at scale~\cite{zheng2026solidattention,powerinfer}. 
SSDs can provide TB-scale capacity, but transferring KV entries back to GPUs is constrained by bandwidth~\cite{sheng2023flexgen,lee2024infinigen}. Computational storage devices (CSDs)~\cite{lee2022smartsage,smartssd} combine high-capacity flash with on-device compute, allowing attention to access KV caches locally and reducing data transfers to GPUs. Recent work such as InstAttention~\cite{pan2025instattention} demonstrates the feasibility of executing attention on CSD FPGAs with KV caches stored in NAND flash.

However, at the million-token context scale, we observe that GPU-only and CSD-only attention execution face complementary hardware limitations (Observation \#1 in \S\ref{sec:challenge} with the GLM-5.3): $(i)$ GPU-only execution is constrained by limited HBM capacity, since the KV cache alone requires 2.5$\times$ the memory of eight NVIDIA A100 GPUs; $(ii)$ CSD-only execution suffers from limited FPGA compute, which increases computation latency by 54.7$\times$ as context length scales from 2K to 1M.

Fortunately, the million-token context scale also drives the adoption of \textit{sparse attention} in flagship LLMs (e.g., DeepSeek V3.2~\cite{deepseekv32} and GLM-5.3~\cite{glm5report}), creating opportunities for efficient decoding. We observe that two operators of sparse attention also exhibit complementary resource demands (Observation \#2 in \S\ref{sec:opportunity}): $(i)$ Lightning Indexer (IDX) grows its computation demands with context length but operates on compact indexer key caches; $(ii)$ Sparse Flash Attention (SFA) maintains bounded computation with context length while retaining the full historical KV caches.

Interestingly, we find that the complementary demands of IDX and SFA (Observation \#2) match the complementary capabilities of GPUs and CSDs (Observation \#1). 
This match motivates \sysname, a GPU-CSD orchestration system that orchestrates compute-intensive IDX on GPUs and storage-intensive SFA on CSDs.
To further improve decoding throughput, \sysname uses KV caching and placement to reduce storage access overhead and pipelines execution across GPUs and CSDs to improve device utilization.

We implement \sysname, open-sourced at \url{https://anonymous.4open.science/r/Anonymous-Submission-3B7B}. We evaluate \sysname on flagship LLMs, DeepSeek V3.2 and GLM-5.3, scaling context lengths from 128K to 2M tokens and batch sizes from 1 to 64. At million-token scale, \sysname achieves 5.8$\times$ and 23$\times$ the decoding throughput of GPU-only and CSD-only baselines, respectively. 
\section{Background and Related Work}
\label{sec:bg}

\paragraph{Scaling LLM decoding.}
LLM inference begins with \textit{prefilling}, which processes the input tokens as the initial \textit{context}, and continues with autoregressive \textit{decoding}, which extends that context one token at a time. At each decoding step, the model executes \textit{attention} and mixture of experts (MoE).
Specifically, attention uses the current token's query (Q) and historical keys (K) and values (V) to compute the attention output. The \textit{KV cache} stores these keys and values for reuse across decoding steps. In classic decoding~\cite{vaswani2017attention,vllm,sglang}, each attention step accesses the \textit{entire} historical KV cache, with both the attention computation and KV-cache footprint growing linearly with context length.  

Across generations of LLMs, driven by AI agent applications~\cite{anthropic2025longrunning,manus2025contextengineering,zhang-etal-2024-codeagent,openai2025codex}, context lengths have scaled from thousands of tokens (e.g., 2K for OPT-13B~\cite{zhang2022opt}) to millions of tokens (e.g., 1M for GLM-5.3~\cite{glm5report}). This scaling substantially grows both KV-cache capacity and attention computation, making efficient LLM decoding increasingly challenging. This paper focuses on LLM decoding, particularly KV-cache storage and attention computation at million-token scale.

\paragraph{Long-context decoding with CSD-based offloading.}
On the device side, FlexGen~\cite{sheng2023flexgen} explores offloading KV caches from GPU HBM to SSDs to address the capacity demands of long contexts, but limited PCIe bandwidth becomes the decoding bottleneck. Computational storage devices (CSDs) offer a promising solution by leveraging near-storage computing (e.g., FPGA~\cite{smartssd}) to exploit their high-capacity flash and high internal bandwidth~\cite{lee2022smartsage,smartssd}. Recent studies explore near-storage attention execution: $(i)$ InstAttention~\cite{pan2025instattention} develops a flash-aware attention engine and a KV-cache-oriented FTL, achieving 30 tokens/s for OPT-13B at 2K context; $(ii)$ HILOS~\cite{jang2026cost} introduces cooperative X-cache and a memory-efficient attention accelerator, achieving 0.53 tokens/s for OPT-66B at 32K context. Existing CSD-based studies execute attention at thousand-token contexts. In this paper, we target million-token contexts and are the first to exploit the divergent capabilities of GPUs and CSDs for efficient decoding.

\begin{figure}[t]
    \centering
    \begin{subfigure}[b]{0.49\columnwidth}
        \centering
        \includegraphics[width=\linewidth]{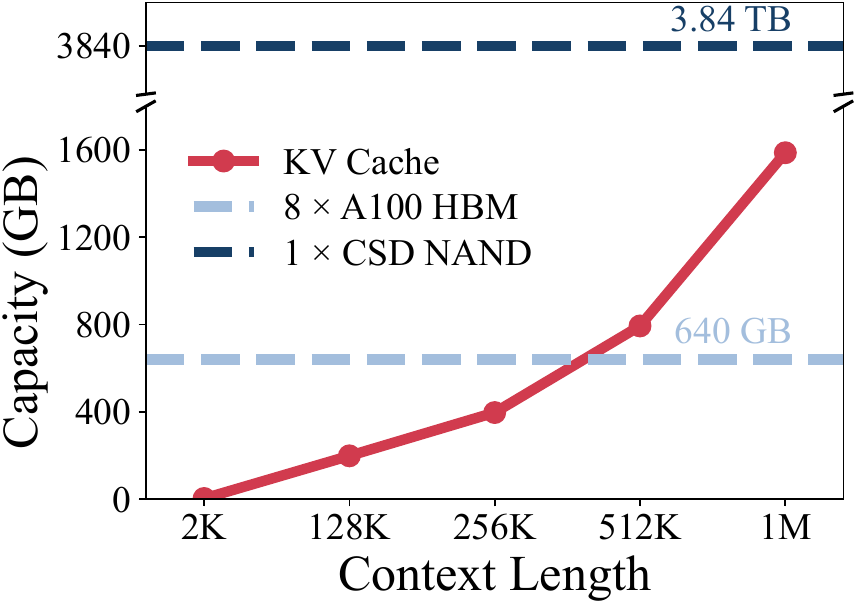}
        \caption{Capacity limit.}
        \label{fig:storage_challenge}
    \end{subfigure}
    \hfill
    \begin{subfigure}[b]{0.49\columnwidth}
        \centering
        \includegraphics[width=\linewidth]{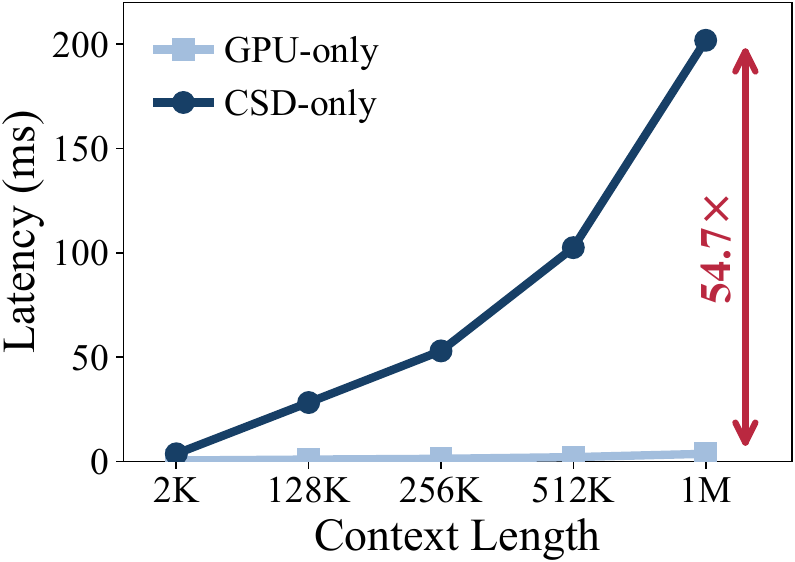}
        \caption{Computation latency.}
        \label{fig:compute_challenge}
    \end{subfigure}
    \caption{Scaling limitations of GPU-only and CSD-only execution in GLM-5.3.}
    \label{fig:scaling_challenges}
    \vspace{-15pt}
\end{figure}

\paragraph{Long-context decoding with sparse attention.}
On the algorithmic side, DeepSeek~\cite{deepseekv32} pioneers the adoption of \textit{sparse attention} mechanisms that  sparsely computes attention over a subset of historical tokens in large-scale LLMs to address the computational demands of long contexts. Following this trend, flagship LLMs such as GLM~\cite{glm5report}, MiniMax~\cite{lai2026minimaxsparseattention}, and MiMo~\cite{gao2026mimosparse} have increasingly adopted sparse attention mechanisms, with \textit{DeepSeek Sparse Attention} (DSA) emerging as a representative design adopted by flagship models from both DeepSeek and GLM. DSA organizes attention execution into two operators: $(i)$ Lightning Indexer (IDX) computes relevance scores between the current query and cached indexer keys of historical tokens, and selects the top-$k$ (typically 2,048~\cite{deepseekv32,glm5report}) most relevant token indices; $(ii)$ Sparse Flash Attention (SFA) retrieves the corresponding KV entries from the historical KV cache and computes attention over the selected tokens. In this paper, we focus on DSA execution, and are the first to co-design the divergent demands of IDX and SFA with divergent hardware capabilities.
\section{Limitations and Opportunities}
\label{sec:motivation}

Driven by the growing demands of LLM applications, context lengths have scaled from thousands of tokens (e.g., 2K for OPT-13B~\cite{zhang2022opt} in InstAttention~\cite{pan2025instattention}) to millions (e.g., 1M for GLM-5.3~\cite{glm5report} in this paper). As an example, we use GLM-5.3 with batch size 16 and BF16 KV caches. Based on the scaling characteristics of KV-cache capacity~\cite{vllm,prabhu2025vattention} and the formulated attention computation analysis~\cite{ye2025flashinfer,dao2024flashattention2}, we estimate that the KV-cache capacity increases from approximately 3.1 GB to 1.6 TB, while attention computation increases from approximately 2.4 GFLOP to 140 GFLOP per layer per decoding step. We next examine the limitations of existing attention implementations and the opportunities offered by sparse attention at million-token scale.

\subsection{Hardware Limitations at Million-Token Scale}
\label{sec:challenge}

\paragraph{Observation \#1: complementary hardware capabilities.}
Existing long-context attention execution follows two polarized device-centric paradigms: $(i)$ GPU-only, which executes attention on GPU SMs with KV caches stored in HBM, following conventional GPU-based attention~\cite{vllm,sglang}; and $(ii)$ CSD-only, which executes attention on CSD FPGAs with KV caches stored in NAND flash, following InstAttention and HILOS~\cite{pan2025instattention,jang2026cost}. 

To examine their capabilities under million-token scale, we evaluate GLM-5.3 on a platform equipped with 8 NVIDIA A100 GPUs and 16 CSDs (see configuration details in~\S\ref{sec:setup}). Fig.~\ref{fig:scaling_challenges} illustrates the scaling limitations of these two paradigms.

\begin{figure}[t]
    \centering
    \begin{subfigure}[b]{0.49\columnwidth}
        \centering
        \includegraphics[width=\linewidth]{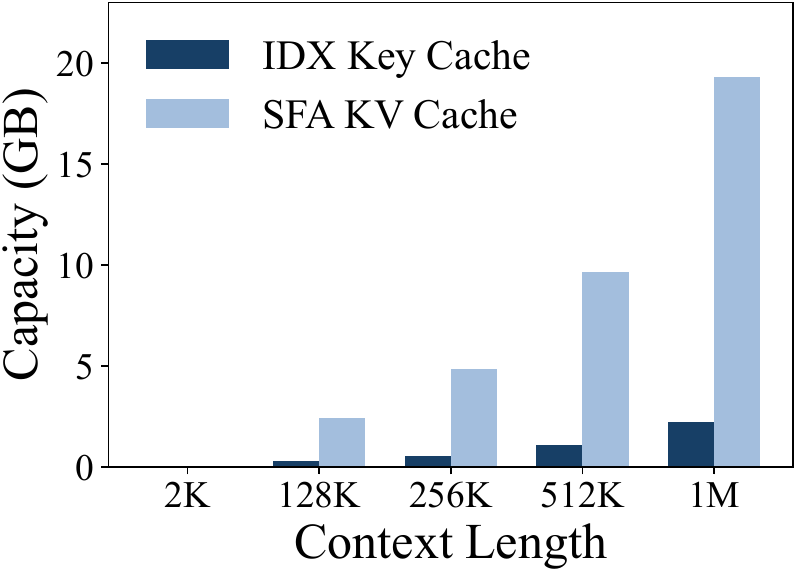}
        \caption{Cache capacity.}
        \label{fig:storage_insight}
    \end{subfigure}
    \hfill
    \begin{subfigure}[b]{0.49\columnwidth}
        \centering
        \includegraphics[width=\linewidth]{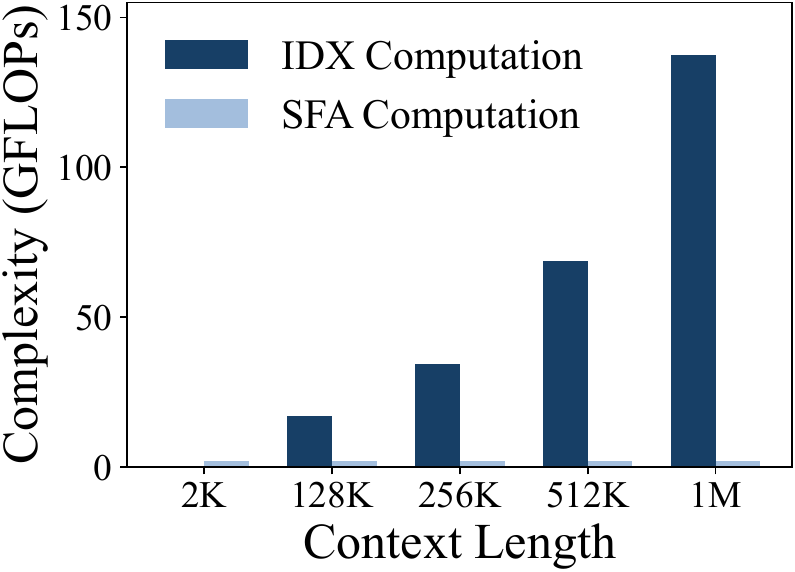}
        \caption{Attention computation.}
        \label{fig:compute_insight}
    \end{subfigure}
    \caption{Resource demands of IDX and SFA in a layer of GLM-5.3.}
    \label{fig:operator_scaling}
    \vspace{-15pt}
\end{figure}

\begin{itemize}[leftmargin=10pt]
    \item \textbf{GPU-only: storage limitation.} As shown in Fig.~\ref{fig:storage_challenge}, GPU-only execution is constrained by limited HBM capacity. The KV-cache demand exceeds the aggregate 640 GB HBM capacity of eight A100 GPUs at 512K context, reaching approximately 1.6 TB at 1M, even without accounting for model weights. In contrast, a single 3.84 TB CSD provides sufficient NAND capacity for the full KV cache.

    \item \textbf{CSD-only: computation limitation.} As shown in Fig.~\ref{fig:compute_challenge}, CSD-only execution is constrained by limited FPGA computing capability. As context length increases from 2K to 1M, CSD-side attention computation latency increases by approximately 54.7$\times$, becoming the dominant bottleneck. In contrast, GPU-side attention computation remains below 4 ms even at 1M context.
\end{itemize}

\subsection{Algorithmic Opportunities in Sparse Attention}
\label{sec:opportunity}

\paragraph{Observation \#2: complementary operator demands.}
Context scaling has also driven the adoption of sparse attention in flagship LLMs. Sparse attention decomposes attention execution into two operators, IDX and SFA (detailed in \S\ref{sec:bg}). 

To examine their computational and storage demands, we analyze how these two operators scale with context length using GLM-5.3, following the measurement setup in \S\ref{sec:challenge}.

\begin{itemize}[leftmargin=10pt]
    \item \textbf{IDX: compute-intensive but compact footprint.}
    Fig.~\ref{fig:compute_insight} shows that IDX computation grows linearly with context length, increasing by 512$\times$ from 2K to 1M, reaching approximately 137 GFLOPs at 1M contexts and accounting for $\frac{137~\text{GFLOPs}}{140~\text{GFLOPs}} = 98\%$ attention computation. Meanwhile, Fig.~\ref{fig:storage_insight} shows that IDX operates on a relatively compact indexer key cache.

    \item \textbf{SFA: storage-intensive but bounded computation.}
    Fig.~\ref{fig:storage_insight} shows that SFA must retain the full historical KV cache despite retrieving only the selected top-$k$ entries during each decoding step. Its cache capacity grows linearly with context length, reaching approximately 1.55 TB at 1M contexts. Meanwhile, Fig.~\ref{fig:compute_insight} shows that SFA maintains approximately 2.15 GFLOPs regardless of context length.
\end{itemize}

\subsection{Main Idea}
\label{sec:mainidea}

Interestingly, we find that the complementary resource demands of IDX and SFA (Observation \#2) \textit{match} the complementary hardware capabilities of GPUs and CSDs (Observation \#1): GPUs provide the compute required by IDX, while CSDs offer the storage capacity required by SFA. Motivated by this matching, we propose \textit{GPU-CSD orchestration}, which maps attention operators to divergent devices according to their resource demands.

Based on this main idea, we propose \sysname, a GPU-CSD collaborative decoding system that $(i)$ executes IDX on GPU SMs with its compact indexer key cache in HBM and $(ii)$ offloads SFA on CSD FPGAs with the full historical KV cache stored in NAND flash. Compared with GPU-only execution, \sysname alleviates HBM capacity constraints by offloading the massive KV cache to CSDs. Compared with CSD-only execution, \sysname accelerates IDX using GPU computing power and frees FPGA DSP and LUT resources for SFA parallelism, improving overall decoding throughput.

\section{Design and Implementation}
\label{sec:design}

\subsection{\sysname Architecture}
\label{sec:architecture}

\begin{figure}[t]
    \centering
    \includegraphics[width=\linewidth]{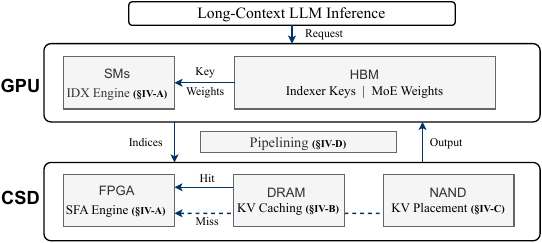}
    \caption{Overview of \sysname.}
    \label{fig:architecture}
    \vspace{-10pt}
\end{figure}

\paragraph{Overview.} 
Fig.~\ref{fig:architecture} shows the architecture of \sysname, which consists of two collaborating components: a GPU subsystem and a CSD subsystem, to support LLM inference at scale.

\paragraph{IDX engine.}
On the GPU side, we build an IDX engine based on the official GPU implementations~\cite{glm5report,deepseekv32}. Given the current query, the engine computes relevance scores against the historical indexer keys stored in HBM. It then selects the top-$k$ relevant token positions and dispatches their indices to the CSD for subsequent attention computation. The GPU also executes the model's layers on its SMs, while keeping model weights and compact historical indexer keys in HBM.

\paragraph{SFA engine.}
On the CSD side, we develop an FPGA-based SFA engine to execute attention near storage. Upon receiving the selected indices, the engine performs QK computation, softmax normalization, and probability-value (PV) aggregation over selected KV entries. To improve FPGA resource efficiency, we share multiply-accumulate (MAC) resources across QK and PV computation and buffer intermediate results in on-chip memory. We employ memory banking and interleaved accumulation to improve computational parallelism, while overlapping DDR page loading and KV processing.

Note that \sysname distributes IDX and SFA across divergent devices, introducing device-specific KV access, storage organization as well as cross-device execution limitations; therefore, we propose the following three modules:
\begin{itemize}[leftmargin=10pt]
    \item \textbf{KV caching module:} 
    It uses CSD DRAM to cache frequently accessed KV entries, reducing NAND accesses by exploiting temporal locality (\S\ref{subsec:cache}).
    
    \item \textbf{KV placement module:} 
    It co-locates KV entries across layers in NAND flash to improve page utilization and reduce read amplification (\S\ref{subsec:placement}).
    
    \item \textbf{Pipelining module:} 
    It overlaps GPU-side IDX and MoE with CSD-side SFA across micro-batches to improve heterogeneous device utilization (\S\ref{subsec:pipeline}).
\end{itemize}

\subsection{Locality-Aware KV Caching}
\label{subsec:cache}

\paragraph{Limitation: IOPS bottleneck.}
IDX generates $B \times k$ fine-grained random KV I/Os per SFA layer per decoding step, with the I/O demand scaling linearly with batch size $B$. For example, with a batch size of 16 and top-$k$ of 2,048~\cite{glm5report,deepseekv32}, SFA requires up to 32,768 KV I/Os without caching or request coalescing. Our profiling shows that flash I/O can account for 71.8\% of attention execution latency. Even with an optimistic budget of 1 ms for flash I/O per attention layer, completing these reads requires 32.8 MIOPS, far exceeding the 1 MIOPS peak random-read performance of Samsung 980 Pro~\cite{samsung980pro}.

\begin{figure}[t]
    \centering
    \includegraphics[width=0.95\linewidth]{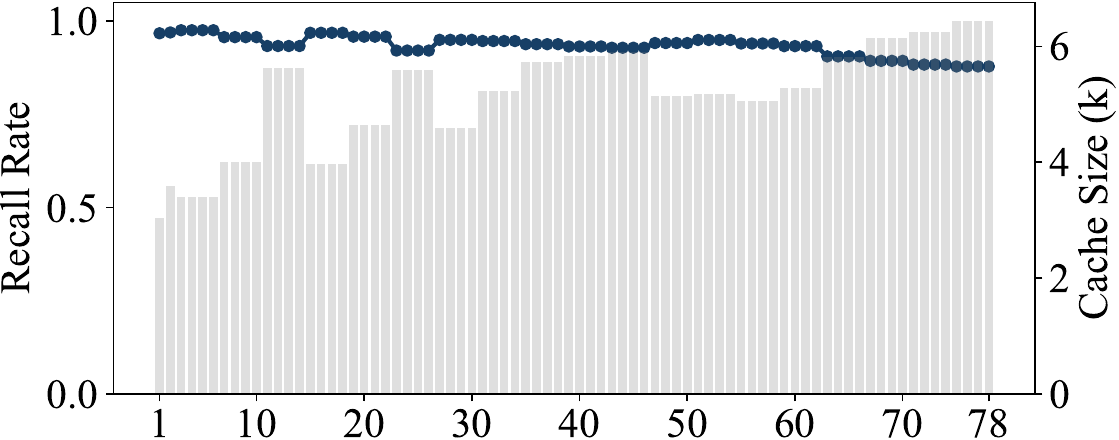}
    \caption{Temporal locality of selected KV entries across 78 layers of GLM-5.3.}
    \label{fig:LRU}
    \vspace{-10pt}
\end{figure}

\paragraph{Design idea: temporal locality.}
To address this limitation, we first investigate the temporal locality~\cite{zheng2026solidattention,indexcache} of sparse KV accesses by profiling GLM-5.3 on LongBench over 256 decoding steps, using the selected top-2048 KV entries from the previous 10 steps as an LRU history. As shown in Fig.~\ref{fig:LRU}, the historical KV entries achieve an average next-step recall of 93.43\% across $78$ layers, while requiring only $5.2$K cached KV entries per layer on average. This finding reveals substantial temporal locality across decoding steps.

\paragraph{Analysis.} We next analyze the feasibility of KV caching under limited DRAM capacity of CSD. Assuming a 90\% cache hit rate from the design idea, the required IOPS decreases from 32.8 MIOPS to 3.28 MIOPS within a 1 ms window. Moreover, caching these KV entries requires approximately 7.5 GB of DRAM at a batch size of 16, which fits within the 16 GB on-device DRAM of Samsung's SmartSSD Gen2~\cite{smartssd2}. 

\paragraph{Design details.}
\sysname implements an on-device LRU cache in CSD DRAM to exploit the temporal locality of sparse KV accesses, which consists four steps: \ding{172} \underline{Cache Hit}.
The CSD first looks up the selected KV entries in the DRAM cache. On a cache hit, the requested KV entries are served directly from DRAM. \ding{173} \underline{Cache Miss}. The CSD fetches the missing KV entries from NAND flash and inserts them into the DRAM cache, evicting the least recently used entries. \ding{174} \underline{SFA Computation}. Once the required KV entries are available, the CSD FPGA performs SFA computation using the retrieved KV entries. \ding{175} \underline{KV Writeback}.
Newly generated KV entries are buffered in CSD DRAM, and writing them back to NAND flash is deferred until flash resources become available to avoid write–read contention.

\subsection{Page-Aligned KV Placement}
\label{subsec:placement}

\begin{figure}[t]
    \centering
    \includegraphics[width=\linewidth]{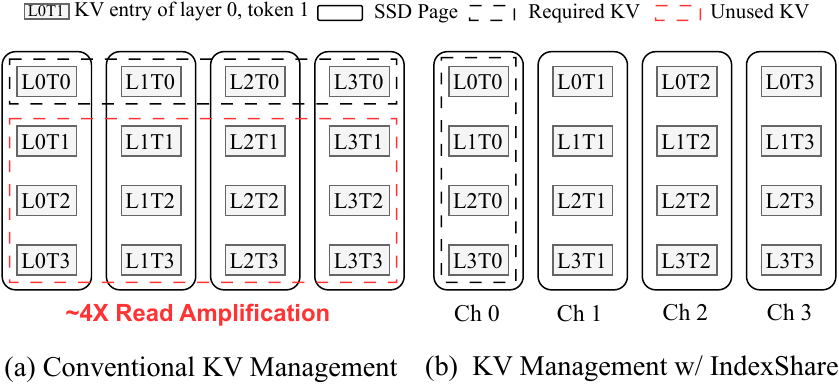}
    \caption{Comparison of conventional layer-wise KV placement and \sysname's page-aligned KV placement.}
    \label{fig:kv_placement}
    \vspace{-10pt}
\end{figure}

\paragraph{Limitation: read amplification.}
Beyond the high IOPS demand, SFA's fine-grained KV retrieval is also poorly aligned with the page-based access granularity of NAND flash. As shown in Fig.~\ref{fig:kv_placement}(a), conventional layer-wise KV placement~\cite{vllm,zheng2026solidattention} stores each layer's KV entries independently. For example, when IDX selects token 0, SFA needs to retrieve its corresponding KV entry from the NAND flash. For GLM-5.3, each KV entry occupies approximately 1~KiB~\cite{glm5report,deepseekv32}, but accessing it independently requires reading an entire 4~KiB flash page~\cite{agrawal2008design}. This results in nearly 4$\times$ read amplification, wasting flash bandwidth during decoding.

\paragraph{Design idea: shared indices.}
Recent sparse-attention LLMs in the GLM and DeepSeek families support cross-layer reuse of top-$k$ token indices~\cite{glm5report,deepseekv41}. For example, GLM adopts IndexShare~\cite{glm5report}, which allows four consecutive attention layers to share the same indices while maintaining separate historical KV caches. Even without explicit index sharing, adjacent DSA layers exhibit index overlap (70-100\%\cite{indexcache}). This motivates packing corresponding KV entries to align page size.

\paragraph{Design details.}
\sysname employs page-aligned KV placement with channel interleaving, as illustrated in Fig.~\ref{fig:kv_placement}(b), which consists of three steps: \ding{172} \underline{KV Separation}. To align KV storage with the 4 KiB flash page granularity, each 1,152-byte KV entry is separated into a 1,024-byte latent vector and a 128-byte RoPE key, enabling page-aligned packing of both components. \ding{173} \underline{Page Alignment}. Exploiting IndexShare, latent vectors of a token across four consecutive layers are packed into a single 4 KiB page (e.g., L0T0-L3T0 in Fig.~\ref{fig:kv_placement}(b)), while grouping 32 RoPE keys into another 4 KiB page. The KV caches of all four layers are fetched once in a coalesced page, and retained for reuse by subsequent layers. \ding{174} \underline{Channel Paralleling}. To exploit NAND channel-level parallelism, consecutive token groups are distributed across flash channels in a round-robin manner (e.g., T0-T3 across Ch0-Ch3 in Fig.~\ref{fig:kv_placement}(b)). Subsequent token groups cycle through the channels, enabling concurrent NAND reads.

\subsection{Interleaved GPU-CSD Pipelining}
\label{subsec:pipeline}

\begin{figure}[t]
    \centering
    \includegraphics[width=\columnwidth]{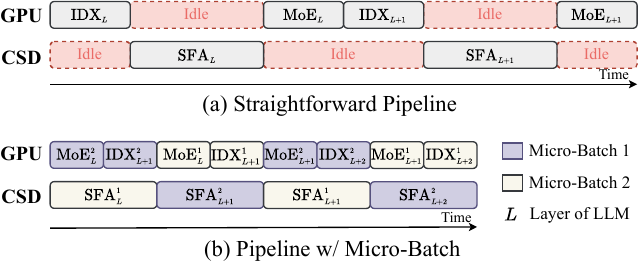}
    \caption{Comparison of conventional execution and \sysname's dual-micro-batch pipeline over two consecutive layers.}
    \label{fig:pipeline}
    \vspace{-10pt}
\end{figure}

\begin{figure*}[t!]
    \centering
    \includegraphics[width=\textwidth]{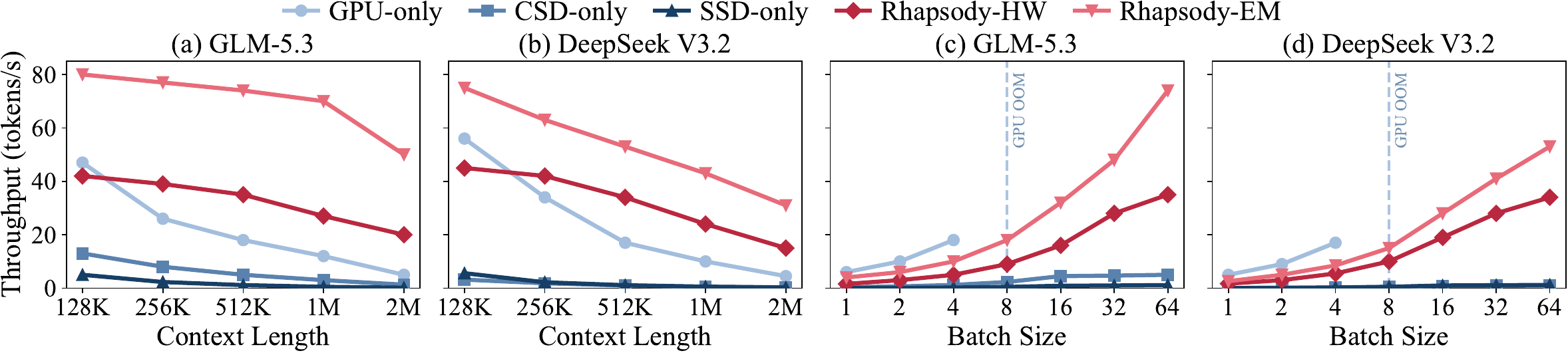}
    \caption{End-to-end decoding throughput of \sysname and baselines on GLM-5.3 and DeepSeek V3.2 by scaling context lengths (a)-(b) and batch sizes (c)-(d) (Exp. 1 and 2).}
    \label{fig:tps}
    \vspace{-10pt}
\end{figure*}

\paragraph{Limitation: resource underutilization.}
Sparse attention consists of two serial operators, IDX and SFA, where SFA depends on the top-$k$ indices produced by IDX. A straightforward pipeline which maps these operators to GPUs and CSDs introduces cross-device dependencies, forcing serial execution. As shown in Fig.~\ref{fig:pipeline}(a), the GPU remains idle during CSD-side SFA execution, while the CSD waits for GPU-side IDX and MoE computations. These idle periods lead to resource underutilization and limit overall decoding throughput.

\paragraph{Design idea: micro-batch overlap.}
Micro-batch pipelining is a well-established technique for overlapping execution across devices~\cite{huang2019gpipe, narayanan2019pipedream}. Inspired by this approach, we exploit the independence of requests within a batch to overlap GPU-side MoE and IDX computation with CSD-side SFA execution across different micro-batches. 

\paragraph{Design details.}
\sysname introduces an interleaved GPU-CSD pipeline, as shown in Fig.~\ref{fig:pipeline}(b), which consists three steps: \ding{172} \underline{Micro-Batch Partitioning}. Each batch is divided into two micro-batches to enable concurrent GPU-CSD execution. \ding{173} \underline{Interleaved Execution}. \sysname overlaps CSD-side SFA of one micro-batch with GPU-side MoE and IDX of the other micro-batch (e.g., overlapping $\mathrm{SFA}_L^1$ of layer $L$ and micro-batch 1 with $\mathrm{MoE}_L^2$ and $\mathrm{IDX}_{L+1}^2$ in Fig.~\ref{fig:pipeline}(b)). The two micro-batches alternate between GPU and CSD execution while respecting operator dependencies. \ding{174} \underline{Parallel CSD Dispatch}.
To further exploit CSD parallelism, \sysname partitions each micro-batch into smaller sub-batches and distributes them across multiple CSDs for concurrent SFA execution at scale.

\section{Evaluation}
\label{sec:exp}

\subsection{Experimental Setup}
\label{sec:setup}

\begin{table}[t]
    \centering
    \small
    \setlength{\tabcolsep}{5pt}
    \begin{tabular}{lccccc}
        \toprule
        Type & LUT & FF & BRAM & URAM & DSP \\
        \midrule
        \sysh & 78\% & 31\% & 90\% & 85\% & 86\% \\
        \syse & 71\% & 24\% & 84\% & 82\% & 69\% \\
        \bottomrule
    \end{tabular}
    \caption{FPGA resource utilization of \sysname.}
    \label{tab:fpga_resource_utilization}
    \vspace{-10pt}
\end{table}

\paragraph{Platform.}
We implement \sysname based on Ubuntu 20.04, CUDA 12.4, PyTorch 2.6.0, and Transformers 5.15.0. We evaluate \sysname on a server equipped with eight NVIDIA A100 GPUs (80 GB HBM each~\cite{nvidiaA100}). 

\paragraph{Configuration.}
We evaluate two configurations of \sysname: $(i)$ \sysh, deployed on first-generation Samsung SmartSSDs~\cite{smartssd} featuring a KU15P FPGA, 4 GB of DRAM, 3.84 TB of NAND flash, and a PCIe Gen3$\times$4 interface; $(ii)$ \syse, emulated using CEMU~\cite{zhang2026cemu} based on second-generation Samsung SmartSSDs~\cite{smartssd2} featuring a Versal VM1802 FPGA, 16 GB of DRAM, and a PCIe Gen4$\times$4 interface. The FPGA resource utilization of \sysname is summarized in Table~\ref{tab:fpga_resource_utilization}. We use up to 16 CSDs for both \sysh and \syse. We calibrate CEMU against the first-generation SmartSSD, achieving a relative error ranging from -3.75\% to +6.04\%.

\paragraph{Workloads.}
We evaluate \sysname with GLM-5.3 (744B) and DeepSeek V3.2 (671B) under W4A8 quantization, with BF16 MLA KV caches and FP8 indexer key caches, following the practical deployment~\cite{vllm_ascend_deepseek_v4,echo}. We extend the context length beyond models' native limit (e.g., 2M) to evaluate system scalability. We construct long-context workloads by concatenating samples from LongBench~\cite{bai2024longbenchbilingualmultitaskbenchmark} to reach target input lengths scaling from 128K to 2M tokens. 

\paragraph{Baselines.}
We compare \sysname against three baselines: $(i)$ \underline{GPU-only}, a FlashAttention-style~\cite{dao2024flashattention2} approach that stores both IDX key caches and SFA KV caches in GPU HBM and executes both IDX and SFA in GPU SMs; $(ii)$ \underline{SSD-only}, a FlexGen-style~\cite{sheng2023flexgen} swapping approach that offloads both IDX key caches and SFA KV caches to SSDs while executing both IDX and SFA in GPU SMs; $(iii)$ \underline{CSD-only}, an InstAttention/HILOS-style~\cite{pan2025instattention,jang2026cost} approach that offloads IDX key caches and SFA KV caches to CSD NANDs and executes both IDX and SFA in CSD FPGAs. 

\subsection{Experiments}
\label{subsec:exp}

\paragraph{Scaling context length (Exp. 1).}
We evaluate the throughput scalability of \sysname by scaling the context length from 128K to 2M tokens, using the maximum feasible batch size for each configuration (Exp. 3). We use tokens per second (TPS)~\cite{instattention2025,jang2026cost} as the metric. 

As shown in Fig.~\ref{fig:tps}(a,b), \sysname sustains higher decoding throughput as context length increases. At 1M context, \sysh achieves 2.3-2.4$\times$, 9.0-48$\times$, and 43-54$\times$ higher throughput than GPU-only, CSD-only, and SSD-only, respectively, while \syse further improves these gains to 4.3-5.8$\times$, 23-86$\times$, and 77-140$\times$ across both models. CSD-only and SSD-only exhibit particularly low throughput due to limited computing capability and storage bandwidth, respectively. At 128K-256K contexts, GPU-only faces less HBM capacity pressure and can sustain a sufficient batch size, achieving throughput comparable to \sysh, while \syse consistently delivers the highest throughput. As context length increases to 2M, \syse maintains a 6.9-10$\times$ throughput over GPU-only, demonstrating the potential of GPU-CSD orchestration for million-token decoding.

\paragraph{Scaling batch size (Exp. 2).}
We evaluate throughput scalability by scaling the batch size from 1 to 64 at 512K context length, comparing \sysh and \syse against the same baselines.

As shown in Fig.~\ref{fig:tps}(c,d), \sysname effectively scales decoding throughput with increasing batch size. At small batch sizes (1-4), GPU-only benefits from direct HBM access but runs out of HBM capacity at BS=8. In contrast, both \sysh and \syse support batch sizes up to 64, and continue to benefit from increased batch parallelism. At BS=64, \sysh achieves 7.0-34$\times$ and 28-31$\times$ higher throughput than CSD-only and SSD-only, while \syse further improves these gains to 15-53$\times$ and 44-65$\times$ across both models, verifying the scalability of GPU-CSD orchestration with large batches.

\begin{figure}[t]
    \centering
    \includegraphics[width=\linewidth]{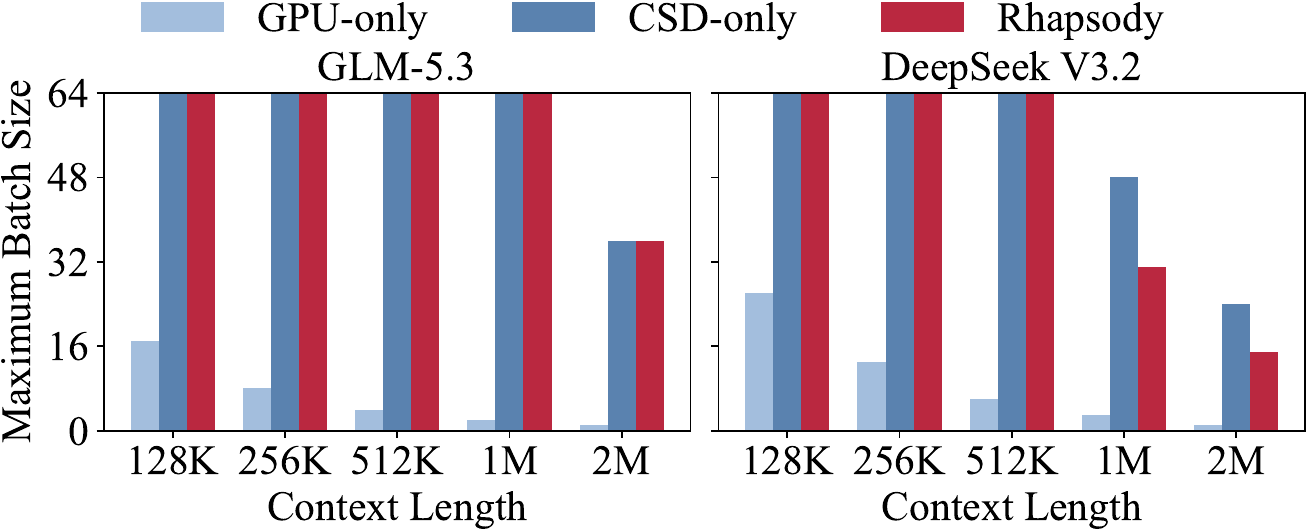}
    \caption{Maximum supported batch size across context lengths, with a search upper bound of 64 (Exp. 3).}
    \label{fig:max_batch_size}
    \vspace{-10pt}
\end{figure}

\begin{figure}[t]
    \centering
    \includegraphics[width=\linewidth]{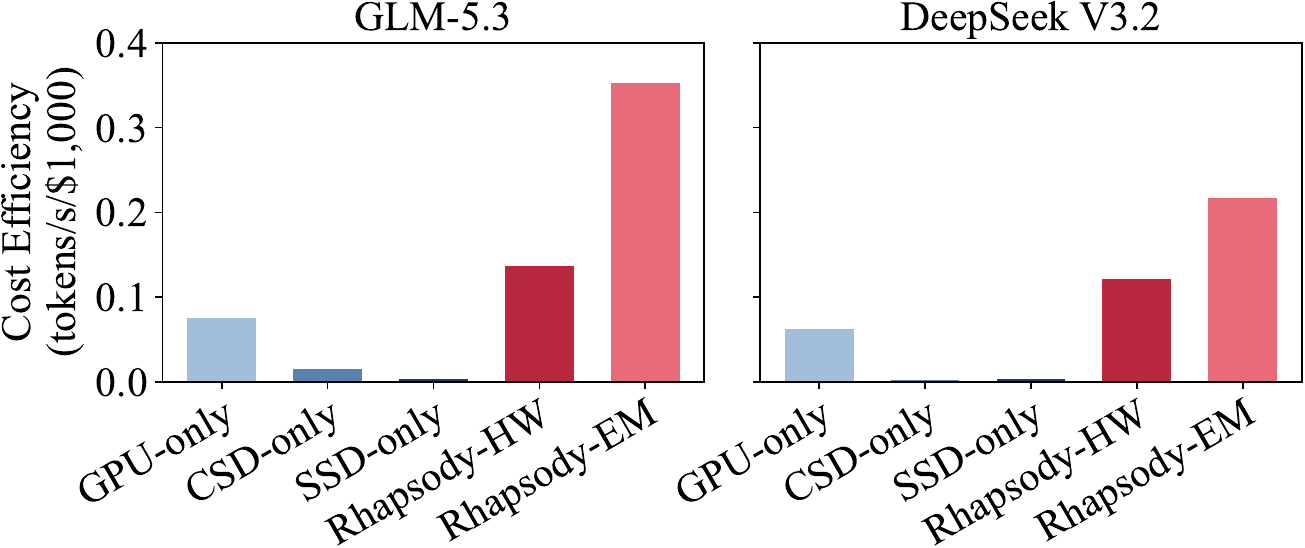}
    \caption{Cost efficiency at 1M context (Exp. 4).}
    \label{fig:cost_efficiency}
    \vspace{-10pt}
\end{figure}

\paragraph{Batch size sensitivity (Exp. 3).}
We evaluate the maximum supported batch size of \sysname as context length scales from 128K to 2M tokens. We search for the maximum feasible batch size up to 64 under hardware resource constraints. 

As shown in Fig.~\ref{fig:max_batch_size}, GPU-only supports progressively smaller batches as context length increases due to limited HBM capacity. In contrast, \sysname supports larger batches, enabling higher request concurrency and contributing to the throughput gains observed in Exp. 1.  Although \sysname supports slightly smaller batches than CSD-only in these configurations, it achieves higher decoding throughput by offloading IDX computation from CSD FPGAs to GPUs, thereby eliminating the CSD-side IDX computation bottleneck. 

\paragraph{Cost efficiency (Exp. 4).}
We evaluate cost efficiency at 1M context length for GLM-5.3 and DeepSeek V3.2, using decoding throughput per thousand dollar (tokens/s/1000\$). We estimate device prices based on market data: \$20,000 per A100 80GB~\cite{gu2025cent,ebay_a100_80gb}, \$400 per SSD, and \$2,400 per CSD~\cite{jang2024smartinfinity}. 

As shown in Fig.~\ref{fig:cost_efficiency}, \sysh and \syse achieve 1.8$\times$ and 4.7$\times$ higher cost efficiency than GPU-only on GLM-5.3, and 1.9$\times$ and 3.5$\times$ on DeepSeek V3.2, respectively. Compared with CSD-only and SSD-only, \sysname achieves up to 86$\times$ and 120$\times$ higher cost efficiency, respectively. Furthermore, \syse improves cost efficiency over \sysh by 2.6$\times$ and 1.8$\times$ on the two models, respectively. These results show that \sysname translates additional CSD resources into effectively throughput gains.

\begin{figure}[t]
    \centering
    \includegraphics[width=\linewidth]{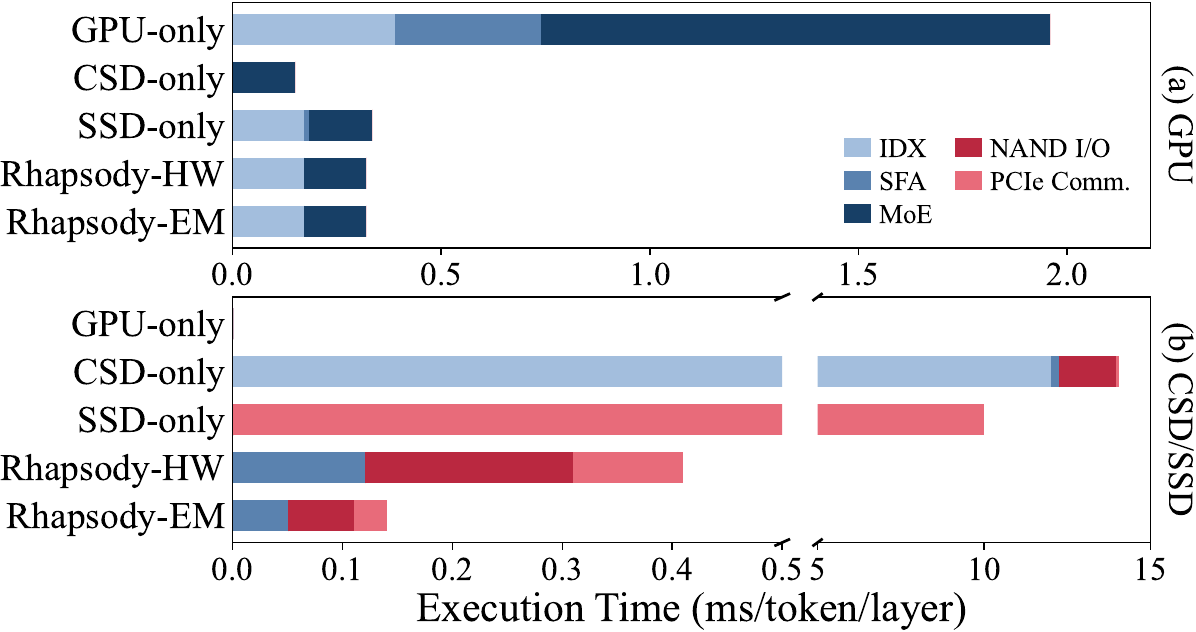}
    \caption{Per-layer execution-time breakdown of GLM-5.3 at 1M context length (Exp. 5).}
    \label{fig:execution_breakdown}
\end{figure}

\begin{table}[t]
    \centering
    \setlength{\tabcolsep}{5pt}
    \begin{tabular}{lcc}
        \toprule
        Configuration & Normalized TPS & Improvement \\
        \midrule
        CSD-only           & 4.5\%   & -- \\
        + GPU-CSD Orch.    & 24.0\%  & 5.3$\times$ \\
        + KV Caching       & 39.0\%  & 62\% \\
        + KV Placement     & 60.0\%  & 55\% \\
        + Pipelining     & 100.0\% & 67\% \\
        \bottomrule
    \end{tabular}
    \caption{Incremental ablation study (Exp. 6).}
    \label{tab:ablation}
    \vspace{-10pt}
\end{table}

\paragraph{Execution breakdown (Exp. 5).}
We breakdown the execution-time at 1M context under maximum throughput. We measure the average per-token, per-layer latency (ms/token/layer) of IDX, SFA, MoE, NAND I/O, and PCIe communication on the GPU and CSD/SSD sides. 

As shown in Fig.~\ref{fig:execution_breakdown}, GPU-only incurs substantial IDX, SFA, and MoE computation overhead. By offloading SFA and historical KV caches to CSDs, \sysh and \syse reduce GPU computation and HBM occupancy, enabling larger batches to amortize per-token GPU overheads. Meanwhile, executing IDX on GPUs eliminates the CSD-side computation bottleneck (12 ms/token/layer), while near-storage SFA reduces PCIe communication compared with SSD-only. Compared with \sysh, \syse further reduces storage-side execution overhead, demonstrating the performance potential of next-generation CSDs.

\paragraph{Ablation study (Exp. 6).}
We conduct an ablation study on GLM-5.3 at 1M context and BS=16, progressively enabling GPU-CSD orchestration, KV caching, KV placement, and pipelining over the CSD-only baseline. As shown in Table~\ref{tab:ablation}, GPU-CSD orchestration improves throughput by 5.3$\times$, while caching, placement, and pipelining provide additional gains of 62\%, 55\%, and 67\%, respectively. Together, these optimizations achieve approximately 23$\times$ throughput of CSD-only.
\section{Conclusion}
\label{sec:conclusion}

We propose \sysname, an efficient LLM decoding system that matches the complementary resource demands of IDX and SFA with complementary hardware capabilities of GPU and CSD. \sysname further introduces KV caching, KV placement, and pipelining to improve  throughput. Our evaluation demonstrates the decoding efficiency of
\sysname at million-token context and near-trillion-parameter model scales.

\bibliographystyle{plain}
\bibliography{refs}

@inproceedings{jang2026cost,
  title={A cost-effective near-storage processing solution for offline inference of long-context llms},
  author={Jang, Hongsun and Song, Jaeyong and Shin, Changmin and Noh, Si Ung and Jung, Jaewon and Park, Jisung and Lee, Jinho},
  booktitle={Proceedings of the 31st ACM International Conference on Architectural Support for Programming Languages and Operating Systems},
  year={2026}
}

@inproceedings {echo,
author = {Guangda Liu and Wenhao Chen and Chengwei Li and Zhenyu Ning and Jing Lin and Yiwu Yao and Quan Chen and Shixuan Sun and Jieru Zhao and Minyi Guo},
title = {{ECHO}: Efficient {KV} Cache Offloading with Lossless Prefetching for Serving Native Sparse Attention {LLMs}},
booktitle = {20th USENIX Symposium on Operating Systems Design and Implementation (OSDI 26)},
year = {2026},
}

@inproceedings{pan2025instattention,
  title={InstAttention: in-storage attention offloading for cost-effective long-context LLM inference},
  author={Pan, Xiurui and Li, Endian and Li, Qiao and Liang, Shengwen and Shan, Yizhou and Zhou, Ke and Luo, Yingwei and Wang, Xiaolin and Zhang, Jie},
  booktitle={2025 IEEE International Symposium on High Performance Computer Architecture (HPCA)},
  pages={1510--1525},
  year={2025},
  organization={IEEE}
}

@article{indexcache,
  title   = {{IndexCache}: Accelerating Sparse Attention via Cross-Layer Index Reuse},
  author  = {Bai, Yushi and Dong, Qian and Jiang, Ting and others},
  journal = {arXiv preprint arXiv:2603.12201},
  year    = {2026},
  url     = {https://arxiv.org/abs/2603.12201}
}

@inproceedings{narayanan2019pipedream,
  title     = {{PipeDream}: Generalized Pipeline Parallelism
               for {DNN} Training},
  author    = {Narayanan, Deepak and Harlap, Aaron
               and Phanishayee, Amar and Seshadri, Vivek
               and Devanur, Nikhil R. and Ganger, Gregory R.
               and Gibbons, Phillip B. and Zaharia, Matei},
  booktitle = {Proceedings of the 27th ACM Symposium
               on Operating Systems Principles},
  pages     = {1--15},
  year      = {2019},
  publisher = {ACM},
  doi       = {10.1145/3341301.3359646}
}

@inproceedings{huang2019gpipe,
  title     = {{GPipe}: Efficient Training of Giant Neural Networks
               using Pipeline Parallelism},
  author    = {Huang, Yanping and Cheng, Youlong and Bapna, Ankur
               and Firat, Orhan and Chen, Dehao and Chen, Mia
               and Lee, HyoukJoong and Ngiam, Jiquan
               and Le, Quoc V. and Wu, Yonghui and Chen, Zhifeng},
  booktitle = {Advances in Neural Information Processing Systems},
  volume    = {32},
  pages     = {103--112},
  year      = {2019}
}

@inproceedings{agrawal2008design,
  author = {Nitin Agrawal and Vijayan Prabhakaran and
            Ted Wobber and John D. Davis and
            Mark Manasse and Rina Panigrahy},
  title = {Design Tradeoffs for {SSD} Performance},
  booktitle = {Proceedings of the 2008 USENIX
               Annual Technical Conference},
  pages = {57--70},
  year = {2008},
  publisher = {USENIX Association}
}

@misc{anthropic2025longrunning,
  author       = {{Anthropic}},
  title        = {Effective Harnesses for Long-Running Agents},
  howpublished = {\url{https://www.anthropic.com/engineering/effective-harnesses-for-long-running-agents}},
}

@inproceedings{lee2022smartsage,
  title={Smartsage: training large-scale graph neural networks using in-storage processing architectures},
  author={Lee, Yunjae and Chung, Jinha and Rhu, Minsoo},
  booktitle={Proceedings of the 49th Annual International Symposium on Computer Architecture},
  pages={932--945},
  year={2022}
}

@inproceedings{gu2025cent,
  author    = {Yufeng Gu and Alireza Khadem and Sumanth Umesh and
               Ning Liang and Xavier Servot and Onur Mutlu and
               Ravi Iyer and Reetuparna Das},
  title     = {{PIM Is All You Need}: A {CXL}-Enabled {GPU}-Free
               System for Large Language Model Inference},
  booktitle = {Proceedings of the 30th ACM International Conference
               on Architectural Support for Programming Languages
               and Operating Systems, Volume 2},
  year      = {2025},
  pages     = {862--881},
  publisher = {ACM},
  doi       = {10.1145/3676641.3716267}
}

@misc{ebay_a100_80gb,
  author       = {{eBay}},
  title        = {{NVIDIA Tesla A100 80GB GPU SXM4 Deep Learning
                   Computing Graphics Card OEM}},
  howpublished = {\url{https://www.ebay.com/itm/126596600113}},
}

@inproceedings{jang2024smartinfinity,
  author    = {Hongsun Jang and Jaeyong Song and Jaewon Jung and
               Jaeyoung Park and Youngsok Kim and Jinho Lee},
  title     = {{Smart-Infinity}: Fast Large Language Model Training
               using Near-Storage Processing on a Real System},
  booktitle = {2024 IEEE International Symposium on
               High-Performance Computer Architecture (HPCA)},
  year      = {2024},
  pages     = {345--360},
  publisher = {IEEE},
  doi       = {10.1109/HPCA57654.2024.00034}
}

@misc{lai2026minimaxsparseattention,
      title={MiniMax Sparse Attention}, 
      author={MiniMax Team},
      year={2026},
      eprint={2606.13392},
      archivePrefix={arXiv},
      primaryClass={cs.AI},
      url={https://arxiv.org/abs/2606.13392}, 
}

@misc{bai2024longbenchbilingualmultitaskbenchmark,
      title={LongBench: A Bilingual, Multitask Benchmark for Long Context Understanding}, 
      author={Yushi Bai and Xin Lv and Jiajie Zhang and Hongchang Lyu and Jiankai Tang and Zhidian Huang and Zhengxiao Du and Xiao Liu and Aohan Zeng and Lei Hou and Yuxiao Dong and Jie Tang and Juanzi Li},
      year={2024},
      eprint={2308.14508},
      archivePrefix={arXiv},
      primaryClass={cs.CL},
      url={https://arxiv.org/abs/2308.14508}, 
}

@misc{gao2026mimosparse,
      title={HySparse: A Hybrid Sparse Attention Architecture with Oracle Token Selection and KV Cache Sharing}, 
      author={Xiaomi MIMO Team},
      year={2026},
      eprint={2602.03560},
      archivePrefix={arXiv},
      primaryClass={cs.CL},
      url={https://arxiv.org/abs/2602.03560}, 
}

@article{vaswani2017attention,
  title={Attention is all you need},
  author={Google Team},
  journal={NeurIPS},
  year={2017}
}

@inproceedings{powerinfer,
author = {Song, Yixin and Mi, Zeyu and Xie, Haotong and Chen, Haibo},
title = {PowerInfer: Fast Large Language Model Serving with a Consumer-grade GPU},
year = {2024},
booktitle = {Proceedings of the ACM SIGOPS 30th Symposium on Operating Systems Principles (SOSP)},
}

@INPROCEEDINGS{instattention2025,
  author={Pan, Xiurui and Li, Endian and Li, Qiao and Liang, Shengwen and Shan, Yizhou and Zhou, Ke and Luo, Yingwei and Wang, Xiaolin and Zhang, Jie},
  booktitle={2025 IEEE International Symposium on High Performance Computer Architecture (HPCA)}, 
  title={InstAttention: In-Storage Attention Offloading for Cost-Effective Long-Context LLM Inference}, 
  year={2025},
  volume={},
  number={},
  pages={1510-1525},
  doi={10.1109/HPCA61900.2025.00113}
}

@misc{deepseekv32,
      title={DeepSeek-V3.2: Pushing the Frontier of Open Large Language Models}, 
      author={DeepSeek Team},
      year={2025},
      eprint={2512.02556},
      archivePrefix={arXiv},
      primaryClass={cs.CL},
      url={https://arxiv.org/abs/2512.02556}, 
}

@inproceedings{lee2024infinigen,
  title     = {{InfiniGen}: Efficient Generative Inference of Large Language Models with Dynamic {KV} Cache Management},
  author    = {Lee, Wonbeom and Lee, Jungi and Seo, Junghwan and Sim, Jaewoong},
  booktitle = {18th USENIX Symposium on Operating Systems Design and Implementation (OSDI)},
  pages     = {155--172},
  year      = {2024},
}

@inproceedings{sheng2023flexgen,
  title     = {{FlexGen}: High-Throughput Generative Inference of Large Language Models with a Single {GPU}},
  author    = {Sheng, Ying and Zheng, Lianmin and Yuan, Binhang and Li, Zhuohan and Ryabinin, Max and Chen, Beidi and Liang, Percy and R{\'e}, Christopher and Stoica, Ion and Zhang, Ce},
  booktitle = {ICML},
  year = {2023}
}

@misc{glm5report,
      title={GLM-5: from Vibe Coding to Agentic Engineering}, 
      author={GLM Team},
      year={2026},
      eprint={2602.15763},
      archivePrefix={arXiv},
      primaryClass={cs.LG},
      url={https://arxiv.org/abs/2602.15763}, 
}

@inproceedings{prabhu2025vattention,
  title={vattention: Dynamic memory management for serving llms without pagedattention},
  author={Prabhu, Ramya and Nayak, Ajay and Mohan, Jayashree and Ramjee, Ramachandran and Panwar, Ashish},
  booktitle={Proceedings of the 30th ACM International Conference on Architectural Support for Programming Languages and Operating Systems, Volume 1},
  pages={1133--1150},
  year={2025}
}

@inproceedings{zheng2026solidattention,
  title={SolidAttention:Low-LatencySSD-based serving on Memory-ConstrainedPCs},
  author={Zheng, Xinrui and Wei, Dongliang and Gao, Jianxiang and Song, Yixin and Mi, Zeyu and Chen, Haibo},
  booktitle={24th USENIX Conference on File and Storage Technologies (FAST 26)},
  pages={67--82},
  year={2026}
}

@inproceedings{ye2025flashinfer,
  title     = {{FlashInfer}: Efficient and Customizable Attention Engine for {LLM} Inference Serving},
  author    = {Ye, Zihao and Chen, Lequn and Lai, Ruihang and Lin, Wuwei and Zhang, Yineng and Wang, Stephanie and Chen, Tianqi and Kasikci, Baris and Grover, Vinod and Krishnamurthy, Arvind and Ceze, Luis},
  booktitle = {Proceedings of Machine Learning and Systems},
  volume    = {7},
  year      = {2025},
  url       = {https://proceedings.mlsys.org/paper_files/paper/2025/hash/dbf02b21d77409a2db30e56866a8ab3a-Abstract-Conference.html}
}

@inproceedings{dao2024flashattention2,
  title     = {{FlashAttention-2}: Faster Attention with Better Parallelism and Work Partitioning},
  author    = {Dao, Tri},
  booktitle = {The Twelfth International Conference on Learning Representations},
  year      = {2024},
  publisher = {OpenReview.net},
  url       = {https://openreview.net/forum?id=mZn2Xyh9Ec}
}

@inproceedings{vllm,
  title={Efficient memory management for large language model serving with pagedattention},
  author={Kwon, Woosuk and Li, Zhuohan and Zhuang, Siyuan and Sheng, Ying and Zheng, Lianmin and Yu, Cody Hao and Gonzalez, Joseph and Zhang, Hao and Stoica, Ion},
  booktitle={Proceedings of the 29th symposium on operating systems principles},
  pages={611--626},
  year={2023}
}

@inproceedings{sglang,
  title     = {{SGLang}: Efficient Execution of Structured Language Model Programs},
  author    = {Zheng, Lianmin and Yin, Liangsheng and Xie, Zhiqiang and
               Sun, Chuyue and Huang, Jeff and Yu, Cody Hao and
               Cao, Shiyi and Kozyrakis, Christos and Stoica, Ion and
               Gonzalez, Joseph E. and Barrett, Clark and Sheng, Ying},
  booktitle = {Advances in Neural Information Processing Systems},
  volume    = {37},
  year      = {2024}
}

@article{deepseekv41,
  author  = {{DeepSeek Team}},
  title   = {{DeepSeek-V4.1-Flash}: Pushing the Limits of {KV} Cache Compression},
  journal = {arXiv preprint arXiv:2609.19969},
  year    = {2026},
  doi     = {10.48550/arXiv.2609.19969},
  url     = {https://arxiv.org/abs/2609.19969}
}

@misc{vllm_ascend_deepseek_v4,
    title = {DeepSeek-V4-Pro Deployment},
    author = {{vLLM Ascend}},
    year = {2026},
    howpublished = {\url{https://docs.vllm.ai/projects/ascend/en/latest/tutorials/models/DeepSeek-V4-Pro.html}},
}

@misc{nvidiaA100,
author       = {{NVIDIA}},
title        = {{NVIDIA A100 Tensor Core GPU}},
howpublished = {\url{https://www.nvidia.com/en-us/data-center/a100/}},
}

@inproceedings{zhang-etal-2024-codeagent,
    title = "{C}ode{A}gent: Enhancing Code Generation with Tool-Integrated Agent Systems for Real-World Repo-level Coding Challenges",
    author = "Zhang, Kechi  and
      Li, Jia  and
      Li, Ge  and
      Shi, Xianjie  and
      Jin, Zhi",
    booktitle = "Proceedings of the 62nd Annual Meeting of the Association for Computational Linguistics",
    year = "2024",
}

@misc{openai2025codex,
  author       = {{OpenAI}},
  title        = {Codex},
  howpublished = {\url{https://openai.com/index/introducing-codex/}},
}

@misc{manus2025contextengineering,
  author       = {Ji, Yichao and Zhang, Jiayi and others},
  title        = {Context Engineering for {AI} Agents: Lessons from Building {Manus}},
  year         = {2025},
  month        = jul,
  howpublished = {\url{https://manus.im/blog/Context-Engineering-for-AI-Agents-Lessons-from-Building-Manus}},
}

@article{zhang2022opt,
  title={OPT: Open pre-trained transformer language models},
  author={Zhang, Susan and Roller, Stephen and Goyal, Naman and Romeo, Mikel and Chen, Li and Guo, Xinyi and Mistry, Kaushik and Khandelwal, Tanmay and Kulikov, Kurt and Fan, Juqing and others},
  journal={arXiv preprint arXiv:2205.01068},
  year={2022}
}

@inproceedings{zhang2026cemu,
  title={CEMU: Enabling Full-System Emulation of Computational Storage Beyond Hardware Limits},
  author={Zhang, Qiuyang and Wang, Jiapin and Zhou, You and Xu, Peng and Lu, Kai and Wan, Jiguang and Wu, Fei and Lu, Tao},
  booktitle={Proceedings of the 31st ACM International Conference on Architectural Support for Programming Languages and Operating Systems},
  year={2026}
}

@misc{samsung980pro,
  author       = {{Samsung}},
  title        = {Samsung 980 {PRO} {PCIe} 4.0 {NVMe} {SSD}},
  year         = {2020},
  howpublished = {\url{https://semiconductor.samsung.com/consumer-storage/support/980-pro/}},
}

@misc{smartssd,
  author       = {{Samsung}},
  title        = {{SmartSSD}: Computational {SSD} with Integrated {FPGA}},
  year         = {2021},
  howpublished = {\url{https://www.xilinx.com/content/dam/xilinx/publications/product-briefs/xilinx-smartssd-computational-storage-drive-product-brief.pdf}},
}

@misc{smartssd2,
  author       = {{Samsung}},
  title        = {Emerging {CS SSD} Architectures},
  howpublished = {\url{https://msstconference.org/MSST-history/2023/KacharePresentation.pdf}(MSST)},
}
\end{document}